\pdfoutput=1
\documentclass[10pt]{article}
\usepackage{newtxtext}
\DeclareSymbolFont{timesdigits}{T1}{ptm}{m}{n}
\DeclareMathSymbol{0}{\mathalpha}{timesdigits}{`0}
\DeclareMathSymbol{1}{\mathalpha}{timesdigits}{`1}
\DeclareMathSymbol{2}{\mathalpha}{timesdigits}{`2}
\DeclareMathSymbol{3}{\mathalpha}{timesdigits}{`3}
\DeclareMathSymbol{4}{\mathalpha}{timesdigits}{`4}
\DeclareMathSymbol{5}{\mathalpha}{timesdigits}{`5}
\DeclareMathSymbol{6}{\mathalpha}{timesdigits}{`6}
\DeclareMathSymbol{7}{\mathalpha}{timesdigits}{`7}
\DeclareMathSymbol{8}{\mathalpha}{timesdigits}{`8}
\DeclareMathSymbol{9}{\mathalpha}{timesdigits}{`9}
\usepackage{geometry}
\usepackage{amsmath,amssymb,amsthm}
\usepackage{xcolor}
\definecolor{graycolor}{gray}{0.9} 
\usepackage{microtype}
\usepackage{setspace} 
\usepackage[utf8]{inputenc}
\usepackage[english]{babel}
\usepackage{times}
\usepackage{array}
\usepackage[numbers,sort&compress]{natbib}

\usepackage{titlesec} 
\titleformat {\section} [block] {\raggedright \fontsize{10}{10}\selectfont\bfseries} {\thesection. \space} {0pt} {}
\titlespacing {\section} {0pt} {12pt} {6pt}
\titleformat {\subsection} [block] {\raggedright \fontsize{10}{10}\selectfont\itshape} {\thesubsection .\space} {0pt} {}
\titlespacing {\subsection} {0pt} {12pt} {6pt}
\titleformat {\subsubsection} [block] {\raggedright \fontsize{10}{10}\selectfont} {\thesubsubsection .\space} {0pt} {}
\titlespacing {\subsubsection} {0pt} {12pt} {6pt}
\titleformat {\paragraph} [block] {\raggedright \fontsize{10}{10}\selectfont} {} {0pt} {}
\titlespacing {\paragraph} {0pt} {12pt} {6pt}

\usepackage{array} \newcommand{\PreserveBackslash}[1]{\let\temp=\\#1\let\\=\temp}
\newcolumntype{C}[1]{>{\PreserveBackslash\centering}m{#1}}
\newcolumntype{R}[1]{>{\PreserveBackslash\raggedleft}m{#1}}
\newcolumntype{L}[1]{>{\PreserveBackslash\raggedright}m{#1}}
\usepackage{tabularx}
\usepackage{colortbl}
\usepackage{graphicx}
\usepackage{float}
\usepackage[export]{adjustbox}
\usepackage{caption}
\usepackage{fancyhdr} 
\usepackage[T1]{fontenc}
\usepackage{lastpage}
\usepackage{setspace} 
\usepackage{enumitem}
\usepackage{booktabs}
\usepackage{arydshln}
\usepackage{multirow}
\usepackage{color}
\usepackage{hyperref} 
\hypersetup{
	colorlinks=true,
	linkcolor=blue,
	filecolor=blue,
	urlcolor=black,
	citecolor=cyan,
	pdftitle={Homogeneous Goedel-Type Solutions in Scalar-Gauss-Bonnet Gravity},
	pdfauthor={Abubakir Shermatov, Mardon Abdullaev, Dilshodbek Bardiev},
}

\setcitestyle{open={[},close={]},citesep={,\!},numbers}

\usepackage{url}
\RequirePackage{amsthm}
\newtheoremstyle{scilight}
{12pt}
{12pt}
{\itshape}
{}
{\bfseries}
{.}
{.5em}
{}
\renewenvironment{proof}{
\normalfont 
\noindent 
\textbf{Proof.} 
\hspace{-0.30em}
\vspace{0pt} 
}{
\vspace{12pt} 
\qed 
}
\theoremstyle{scilight}
\newtheorem{theorem}{Theorem}

\newtheorem{corollary}{Corollary}

\newcommand{\GB}{\mathcal G}
\newcommand{\AdS}{\mathrm{AdS}}

\fancypagestyle{firstpage}{\fancyhf{}\cfoot{\footnotesize\thepage}}

\begin{document}
\thispagestyle{firstpage}
\begin{center}
{\fontsize{17pt}{21pt}\selectfont\textbf{Homogeneous G\"odel-Type Solutions in\\ Scalar--Gauss--Bonnet Gravity}\par}
\vspace{14pt}
{\large Abubakir Shermatov\textsuperscript{1,2,*}, Mardon Abdullaev\textsuperscript{3} and Dilshodbek Bardiev\textsuperscript{4,5}\par}
\vspace{10pt}
{\small
\textsuperscript{1}Institute of Theoretical Physics, National University of Uzbekistan, University Str. 4, Tashkent 100174, Uzbekistan\\
\textsuperscript{2}Faculty of Mechanics, Tashkent State Technical University, Tashkent 100095, Uzbekistan\\
\textsuperscript{3}Department of Numerical Technologies, Tashkent Perfect University, Zarkaynar Street 6/1, Tashkent 100002, Uzbekistan\\
\textsuperscript{4}School of Physics, Harbin Institute of Technology, Harbin 150001, China\\
\textsuperscript{5}Ulugh Beg Astronomical Institute, Uzbekistan Academy of Sciences, Astronomy Street~33, Tashkent 100052, Uzbekistan\\[3pt]
\textsuperscript{*}Correspondence: shermatov.abubakir98@gmail.com\par}
\end{center}
\vspace{6pt}
\begin{center}
\begin{minipage}{0.9\textwidth}
\small
\textbf{Abstract:} We study four-dimensional Einstein gravity with a cosmological constant and one canonical real scalar coupled to the Gauss--Bonnet curvature invariant. The coupling is an arbitrary function of the scalar. We add no separate scalar potential, fluid, or other matter. We determine which coupling functions admit rotating homogeneous G\"odel-type solutions. Without assuming any symmetry for the scalar, we show that the field equations force it to vary linearly along the metric's flat spatial direction. Although the Gauss--Bonnet invariant vanishes on these geometries, the variation of the coupling term still contributes to the metric equations. These equations allow only coupling functions that are at most quadratic over the scalar values the solution reaches. A nonconstant exponential coupling therefore admits no rotating homogeneous G\"odel-type solution in the specified theory. The allowed couplings give a causal family of solutions and, for a quadratic coupling with a particular cancellation in the metric equations, an additional family that can contain closed timelike curves. This second case includes the original G\"odel geometry, supported by the scalar and its curvature coupling without a separate fluid. We explain which results recover earlier minimally coupled solutions and which restrictions follow from retaining the full Gauss--Bonnet contribution. The stability of the quadratic solutions remains to be studied.

\vspace{6pt}

\vspace{6pt}
\noindent\textbf{Published in:} \emph{Int. J. Gravit. Theor. Phys.} \textbf{2026}, \emph{2}(4), 6. \href{https://doi.org/10.53941/ijgtp.2026.100027}{https://doi.org/10.53941/ijgtp.2026.100027}
\end{minipage}
\end{center}

\section{Introduction}
G\"odel's solution shows that Einstein's equations admit a homogeneous rotating universe with closed timelike curves~\cite{Godel}. Its homogeneous generalizations also include causal spacetimes. They therefore allow us to ask two separate questions: can a given theory support a rotating geometry, and does that geometry contain closed timelike curves? The standard G\"odel-type metrics are described by a rotation parameter $\omega$ and a curvature parameter denoted by $m^2$. The field equations determine the allowed relations between these parameters~\cite{RT}.

The answer depends on how matter is specified. If an arbitrary anisotropic stress tensor is allowed, one can often choose it to support the desired metric. A more informative question is whether the metric solves a fixed theory in which the matter fields satisfy their own equations. Causal G\"odel-type solutions supported by minimally coupled scalars are already known in Einstein gravity~\cite{RT,KV}. Related geometries have also been constructed in string-inspired models and in scalar--tensor theories with other interactions~\cite{BD,Li,Geng}.

Gödel-type solutions have also been investigated in dynamical Chern--Simons modified gravity by Porfírio et al.~\cite{Porfirio:2016ssx}. The authors demonstrated that this theory admits completely causal rotating solutions for various matter sources, including perfect fluids, scalar and electromagnetic fields, and a cosmological constant. Interestingly, causal vacuum solutions were also found, which are absent in the nondynamical formulation of the theory. These results illustrate how modifications of general relativity can substantially change the conditions under which rotating spacetimes preserve causality.

Here we consider one canonical real scalar, denoted by $\phi$. We denote the four-dimensional Gauss--Bonnet curvature invariant by $ \GB$ and the function that couples the scalar to this invariant by $ F (\phi) $. We retain a cosmological constant but add no fluid or other matter. Exponential couplings arise in dilatonic higher-curvature gravity~\cite{Kanti96}. We also allow a general $F(\phi)$ in order to determine which couplings permit a rotating solution. These interactions give second-order field equations~\cite{Kobayashi}. When $F$ varies, those equations contain derivatives of the coupling, even though a constant multiple of the Gauss--Bonnet invariant has no local effect in four dimensions~\cite{Gurses}.

Two points require care. The standard G\"odel-type metric is a direct product of a three-dimensional spacetime and a flat line. Its Gauss--Bonnet invariant is therefore zero. This simplifies the scalar equation, but the metric variation of $F(\phi)\GB$ can still be nonzero. In addition, a scalar field need not have the same symmetries as its metric~\cite{Smolic,Barjasic}. We use a time coordinate $t$ and cylindrical spatial coordinates $(r,\varphi,z)$, where $r$ is the radial coordinate, $\varphi$ is the azimuthal angle, and $z$ runs along the flat direction. We begin with an arbitrary scalar $\phi(t,r,\varphi,z)$ and derive its allowed dependence from the field equations.

The calculation gives a simple sequence of restrictions. Two spatial components of the scalar gradient must vanish because of the transverse metric equations. The commutator of the corresponding frame vectors then shows that a rotating solution cannot have a time-dependent scalar. The scalar can depend only on $z$, and its own equation makes that dependence linear. The remaining metric equations require $F(\phi)$ to be at most quadratic. We solve those equations completely and show, in particular, that a nonconstant exponential coupling is incompatible with a rotating homogeneous G\"odel-type metric.

The causal Einstein--scalar solution is recovered as a known special case. The additional results concern the full scalar--Gauss--Bonnet equations: the scalar dependence need not be assumed, the allowed couplings are determined, and a quadratic coupling admits solutions that include the original G\"odel parameter relation. Section~\ref{sec:model} introduces the theory and the metric. Section~\ref{sec:alignment} derives the scalar dependence, and Section~\ref{sec:classification} gives the complete solution conditions. Sections~\ref{sec:exp} and~\ref{sec:causality} discuss exponential coupling and causality. We compare with earlier work in Section~\ref{sec:discussion}. The Conclusions summarize which results are recovered and what the present calculation adds.

\section{Theory and Homogeneous G\"odel-Type Geometry}\label{sec:model}
\subsection{Action and Conventions}
Let $g_{\mu\nu}$ be the four-dimensional spacetime metric and let $g$ denote its determinant. We write the coordinates as $x^\mu=(t,r,\varphi,z)$. Greek indices label these four coordinates, repeated indices are summed, and indices are raised with the inverse metric $g^{\mu\nu}$. The metric signature is $(-,+,+,+)$. We denote the Riemann tensor by $R^\alpha{}_{\beta\mu\nu}$, the Ricci tensor by $R_{\mu\nu}$, and the Ricci scalar by $R$. The derivative $\nabla_\mu$ is the covariant derivative of the metric. We use $\phi$ for the canonical real scalar, $F(\phi)$ for its Gauss--Bonnet coupling, $\Lambda$ for the cosmological constant, and $M>0$ for the gravitational mass scale that fixes the coefficient of the Einstein term.

With this notation, the action $S$ is
\begin{equation}
 S=\int d^4x\sqrt{-g}\left[\frac{M^2}{2}(R-2\Lambda)
 -\frac12\nabla_\mu\phi\nabla^\mu\phi+F(\phi)\GB\right],\qquad M^2>0,
 \label{eq:action}
\end{equation}

The Gauss--Bonnet invariant introduced above is the curvature combination
\begin{equation}
 \GB=R_{\mu\nu\rho\sigma}R^{\mu\nu\rho\sigma}-4R_{\mu\nu}R^{\mu\nu}+R^2.
\end{equation}

There is no additional matter and no nonconstant scalar potential. The only constant contribution to the potential energy is the cosmological-constant term already included in~\eqref{eq:action}.

The symbols $\Gamma^\alpha_{\mu\nu}$ denote the Levi--Civita connection coefficients and $\partial_\mu$ denotes a coordinate derivative. Our curvature convention is
\begin{equation}
 R^\alpha{}_{\beta\mu\nu}=\partial_\mu\Gamma^\alpha_{\nu\beta}-\partial_\nu\Gamma^\alpha_{\mu\beta}
 +\Gamma^\alpha_{\mu\lambda}\Gamma^\lambda_{\nu\beta}-\Gamma^\alpha_{\nu\lambda}\Gamma^\lambda_{\mu\beta}.
\end{equation}

We assume smooth fields and a coupling with at least three continuous derivatives. We set the speed of light $c$ and the reduced Planck constant $\hbar$ to one. In these units the canonical scalar has mass dimension one and $F$ is dimensionless. A coefficient multiplying $\phi^2$ in $F$ therefore has dimension length squared.

We use the Einstein tensor $G_{\mu\nu}=R_{\mu\nu}-\tfrac12g_{\mu\nu}R$ and the wave operator $\Box=\nabla_\mu\nabla^\mu$. The shorthand $(\nabla\phi)^2$ means $g^{\mu\nu}\nabla_\mu\phi\nabla_\nu\phi$. A comma followed by $\phi$ denotes the derivative of the coupling with respect to the scalar; for example, $F_{,\phi}=dF/d\phi$. A comma followed by a coordinate denotes a coordinate derivative of the composite function $F(\phi(x))$; in particular, $F_{,zz}=\partial_z^2F$. Repeated labels after the comma indicate repeated derivatives.

The coupling contribution to the metric equation contains a tensor $P_{\mu\rho\nu\sigma}$ built from the curvature:
\begin{align}
 P_{\mu\rho\nu\sigma}={}&R_{\mu\rho\nu\sigma}
 +g_{\mu\sigma}R_{\nu\rho}-g_{\mu\nu}R_{\sigma\rho}
 +g_{\rho\nu}R_{\sigma\mu}-g_{\rho\sigma}R_{\nu\mu}\nonumber\\
 &+\frac{R}{2}(g_{\mu\nu}g_{\sigma\rho}-g_{\mu\sigma}g_{\nu\rho}).\label{eq:P}
\end{align}

\textls[-15]{We denote the canonical scalar stress tensor by $T^\phi_{\mu\nu}$ and the Gauss--Bonnet coupling contribution by $T^{\GB}_{\mu\nu}$. They are}
\begin{align}
 T^\phi_{\mu\nu}&=\nabla_\mu\phi\nabla_\nu\phi-\frac12g_{\mu\nu}(\nabla\phi)^2,\\
 T^{\GB}_{\mu\nu}&=-8P_{\mu\rho\nu\sigma}\nabla^\rho\nabla^\sigma F.\label{eq:GBstress}
\end{align}

The second tensor comes from the interaction in~\eqref{eq:action}; it is not an added matter source. Varying the action gives the scalar and metric equations
\begin{align}
 \Box\phi+F_{,\phi}\GB&=0,\label{eq:scalar}\\
 M^2(G_{\mu\nu}+\Lambda g_{\mu\nu})&=T^\phi_{\mu\nu}+T^{\GB}_{\mu\nu}.\label{eq:metric}
\end{align}

We retain all contributions in these equations before imposing the metric considered below.

\subsection{Metric Family and Rotating Frame}
In the cylindrical coordinates introduced above, let $H(r)$ and $D(r)$ be two metric functions. We take
\begin{equation}
 ds^2=-(dt+H(r)d\varphi)^2+dr^2+D(r)^2d\varphi^2+dz^2,
 \label{eq:godel}
\end{equation}

The rotation parameter $\omega$ and the curvature parameter $m^2$ are constants. With primes on $H$ and $D$ denoting derivatives with respect to $r$, the spacetime-homogeneity conditions are~\cite{RT}
\begin{equation}
 H'/D=2\omega,\qquad D''/D=m^2,\qquad \omega,m^2=\text{constants}.
 \label{eq:homogeneous}
\end{equation}

The notation $m^2$ is conventional: this parameter can be positive, zero, or negative. We study rotating solutions, for which $\omega\ne0$. The calculations apply locally wherever $D\ne0$. A regular axis can be included by extending the fields smoothly.

Capital Latin indices $A,B=0,1,2,3$ label an orthonormal frame, whose metric is $\eta_{AB}=\operatorname{diag}(-1,1,1,1)$ and whose inverse metric is $\eta^{AB}$. We denote its basis one-forms by $\theta^A$ and the dual basis vectors by $e_A$. With $\delta^A{}_B$ denoting the identity matrix, the duality condition is $\theta^A(e_B)=\delta^A{}_B$. Explicitly,
\begin{align}
 \theta^0&=dt+Hd\varphi,&\theta^1&=dr,&\theta^2&=Dd\varphi,&\theta^3&=dz,\\
 e_0&=\partial_t,&e_1&=\partial_r,&
 e_2&=D^{-1}(\partial_\varphi-H\partial_t),&e_3&=\partial_z.
 \label{eq:frame}
\end{align}

The observers with four-velocity $e_0$ rotate with vorticity characterized by $\omega$. In this frame,
\begin{align}
 G_{00}&=3\omega^2-m^2,&G_{11}=G_{22}&=\omega^2,&G_{33}&=m^2-\omega^2,\label{eq:G}\\
 R&=2(\omega^2-m^2),&&&&
\end{align}

All off-diagonal components vanish. As discussed below, rotating observers do not always define a preferred rest frame for the matter.

\subsection{Product Identities}
Let $h_{ab}$ denote the three-dimensional metric in the coordinates $x^a=(t,r,\varphi)$, and let $h^{ab}$ be its inverse. Lowercase Latin indices $a,b,c,d=0,1,2$ refer to this part of spacetime. The full metric~\eqref{eq:godel} can then be written as
\begin{equation}
 ds^2=h_{ab}dx^adx^b+dz^2,\qquad a,b=0,1,2,
\end{equation}

The metric $h_{ab}$ is independent of $z$. We denote its Einstein tensor by $G^{(3)}_{ab}$; the superscript $(3)$ indicates a three-dimensional curvature tensor. In the next identity, $R_{acbd}$, $R_{ab}$, and $R$ are the curvatures of $h_{ab}$. They equal the corresponding components and scalar of the four-dimensional product metric. All curvature components containing a $z$ index vanish. The three-dimensional identity
\begin{align}
 R_{acbd}={}&h_{ab}R_{cd}-h_{ad}R_{cb}-h_{cb}R_{ad}+h_{cd}R_{ab}-\frac{R}{2}(h_{ab}h_{cd}-h_{ad}h_{cb})
 \label{eq:3Did}
\end{align}
implies both $\GB=0$ and the following four-dimensional $P$-tensor identities:
\begin{equation}
 P_{acbd}=0,\qquad P_{acbz}=0,\qquad
 P_{azbz}=-G^{(3)}_{ab}.
 \label{eq:productP}
\end{equation}

The tensor $G^{(3)}_{ab}$ equals the $ab$ block of the four-dimensional Einstein tensor.

The identities~\eqref{eq:productP} hold for any scalar dependence. Substituting them into~\eqref{eq:GBstress} gives
\begin{equation}
 T^{\GB}_{ab}=8F_{,zz}G^{(3)}_{ab}
 \label{eq:generalblockstress}
\end{equation}
even when $\phi$ depends on all four coordinates. Only the second derivative of $F$ along $z$ enters these components of the metric equation. The other coupling contributions are
\begin{equation}
 T^{\GB}_{az}=-8G^{(3)}_{ab}\nabla^z\nabla^bF,\qquad
 T^{\GB}_{zz}=8G^{(3)}_{ab}\nabla^a\nabla^bF.
 \label{eq:otherblocks}
\end{equation}

Thus $\GB=0$ does not remove the coupling from the metric equation.

\subsection{Checking the Metric Variation}\label{sec:variation}
We can check the sign and coefficient in~\eqref{eq:generalblockstress} by introducing a smooth scale factor $a(z)$ for the three-dimensional metric. Write
\begin{equation}
 ds^2=dz^2+a(z)^2h_{ab}dx^adx^b,
\end{equation}

Here $h_{ab}$ is still independent of $z$. Let $h=\det(h_{ab})$, and write $R[h]$ for the Ricci scalar of the metric $h_{ab}$. In this subsection, primes on $a$ mean derivatives with respect to $z$. The Gauss--Bonnet density is
\begin{equation}
 \sqrt{-g}\,\GB=\sqrt{-h}\left[-4R[h]a''+24(a')^2a''\right].
\end{equation}

Let $\sigma(z)$ be a smooth function that vanishes outside a finite interval, and let $\epsilon$ be a small variation parameter. We set $a=1+\epsilon\sigma(z)$ while holding $F$ fixed. Let $ S_{\GB} $ denote the Gauss--Bonnet interaction part of the action, and let $\delta S_{\GB}$ denote its first variation. The second term in the density contributes nothing at first order in $\epsilon$. Integrating the first term twice by parts gives
\begin{equation}
 \delta S_{\GB}=-4\int d^4x\sqrt{-h}\,R[h]F_{,zz}\sigma.  
\end{equation}

On the other hand, the definition of $T^{\GB}_{ab}$ gives
$\delta S_{\GB}=\int\sqrt{-h}\,h^{ab}T^{\GB}_{ab}\sigma$.
Since $h^{ab}G^{(3)}_{ab}=-R[h]/2$, the two calculations agree. This also shows why setting $a=1$ in the action before varying would give an incomplete metric~equation.

\section{The Field Equations Determine the Scalar Dependence}\label{sec:alignment}
We now allow an arbitrary smooth real scalar $\phi(t,r,\varphi,z)$. Let
\begin{equation}
 v_A=e_A\phi,\qquad X=\eta^{AB}v_Av_B,
 \qquad {\cal A}=M^2-8F_{,zz}.
\end{equation}

Using~\eqref{eq:generalblockstress}, we write the three-dimensional part of the metric equations in the orthonormal frame:
\begin{equation}
 {\cal A}G_{AB}+\left(M^2\Lambda+\frac{X}{2}\right)\eta_{AB}=v_Av_B,
 \qquad A,B=0,1,2.
 \label{eq:arbitraryscalarblock}
\end{equation}

At this stage $X$ and $F_{,zz}$ can depend on all coordinates.

\begin{theorem}[Alignment with the flat product direction]\label{thm:alignment}
Suppose that the metric~\eqref{eq:godel} satisfies~\eqref{eq:homogeneous} with $\omega\ne0$ and solves the metric equations of~\eqref{eq:action} for a single smooth real scalar. Then the scalar can depend only on $z$. We do not need to assume that the scalar is stationary or axisymmetric.
\end{theorem}
\begin{proof}
Subtract the orthonormal $22$ equation from the $11$ equation in~\eqref{eq:arbitraryscalarblock}. Since $G_{11}=G_{22}$ and $\eta_{11}=\eta_{22}$, the result is $v_1^2-v_2^2=0$. The off-diagonal $12$ equation gives $v_1v_2=0$. As the scalar is real, these relations imply
\begin{equation}
 v_1=v_2=0.\label{eq:transversezero}
\end{equation}

\textls[-15]{For two vector fields, the commutator $[e_1,e_2]$ means the differential operator $e_1e_2-e_2e_1$. The frame fields satisfy}
\begin{equation}
 [e_1,e_2]=-\frac{D'}D e_2-2\omega e_0.
 \label{eq:commutator}
\end{equation}

Acting on $\phi$ and using~\eqref{eq:transversezero} gives $0=-2\omega v_0$. Because $\omega\ne0$, $v_0=0$ as well. Equation~\eqref{eq:frame} then implies $\partial_r\phi=\partial_t\phi=\partial_\varphi\phi=0$, establishing the claim.
\end{proof}

The proof never divides by ${\cal A}$. It therefore also applies when the coefficient of $G^{(3)}_{ab}$ is zero. Rotation is essential to the argument: the commutator~\eqref{eq:commutator} contains the timelike vector $e_0$ with coefficient $-2\omega$. Once both spatial derivatives in~\eqref{eq:transversezero} vanish, this relation forces the time derivative to vanish as well.

Since $\GB=0$ and $\sqrt{-g}=D(r)$ on a patch with $D>0$, the scalar equation now gives
\begin{equation}
 \Box\phi=\frac{1}{D}\partial_z(D\partial_z\phi)=\phi_{,zz}=0.
\end{equation}

Let $q$ be the constant scalar slope along $z$ and $\phi_0$ its constant offset. The general solution is
\begin{equation}
 \phi=qz+\phi_0,\qquad q,\phi_0=\text{constants}.
 \label{eq:linearphi}
\end{equation}

The result fixes the direction of the scalar gradient. It does not require the scalar to share every metric symmetry: when $q\ne0$, a translation along $z$ changes $\phi$.

The constant-scalar case ($q=0$) cannot support rotation. Both the scalar stress and the coupling contribution then vanish. The vacuum equation is $R_{\mu\nu}=\Lambda g_{\mu\nu}$, and its $zz$ component gives $\Lambda=0$ because the product direction is flat. The three-dimensional metric must then be Ricci-flat. In three dimensions this means that the full curvature vanishes, which is incompatible with~\eqref{eq:G} when $\omega\ne0$. Hence every rotating solution has $q\ne0$.

\section{Allowed Couplings and Exact Solutions}\label{sec:classification}
\subsection{Reduced Equations}
With~\eqref{eq:linearphi}, the scalar stress is
\begin{equation}
 T^\phi_{AB}=\frac{q^2}{2}\operatorname{diag}(1,-1,-1,1),
\end{equation}
while the only nonzero Hessian component of $F$ is $\nabla_z\nabla_zF=F_{,zz}$. Define
\begin{equation}
 B=F_{,zz},\qquad A=M^2-8B,\qquad C=M^2\Lambda+\frac{q^2}{2}.
 \label{eq:ABC}
\end{equation}

The complete independent metric equations become
\begin{align}
 A(3\omega^2-m^2)-C&=0,\label{eq:00}\\
 A\omega^2+C&=0,\label{eq:11}\\
 M^2(m^2-\omega^2+\Lambda)&=\frac{q^2}{2}.
 \label{eq:zz}
\end{align}

The \((2,2)\) component gives the same equation as the \((1,1)\) component, namely Equation \eqref{eq:11}, and  all mixed equations vanish. In particular,~\eqref{eq:otherblocks} vanishes for this scalar profile. Adding~\eqref{eq:00} and~\eqref{eq:11} gives
\begin{equation}
 A(4\omega^2-m^2)=0.
 \label{eq:case}
\end{equation}

No additional equations remain after~\eqref{eq:linearphi} and~\eqref{eq:00}--\eqref{eq:zz} are satisfied.

\subsection{Necessary and Sufficient Coupling Condition}
\begin{theorem}[Classification]\label{thm:classification}
Every rotating homogeneous G\"odel-type solution of~\eqref{eq:action} has $\phi=qz+\phi_0$ with $q\ne0$. For all scalar values reached by the solution, the coupling must be a polynomial with constant coefficients $c_0$, $c_1$, and $\beta$:
\begin{equation}
 F(\phi)=c_0+c_1\phi+\frac{\beta}{2}\phi^2.
 \label{eq:quadratic}
\end{equation}

There are exactly two cases:
\begin{enumerate}[topsep=3pt,parsep=0pt,itemsep=0pt,leftmargin=*,labelsep=5.5mm,align=parleft]
 \item {Case I: $A\ne0$.} The solution satisfies
 \begin{subequations}\label{eq:ordinary}
 \begin{align}
 m^2&=4\omega^2,\qquad
 q^2=\frac{2M^2\omega^2}{1-8\beta\omega^2},\\
 \Lambda&=-\frac{\omega^2(2-24\beta\omega^2)}{1-8\beta\omega^2},
 \end{align}
 \end{subequations}
 subject to $1-8\beta\omega^2>0$ and $1-24\beta\omega^2\ne0$.
 \item {Case II: $A=0$.} This requires $\beta>0$ and gives
 \begin{equation}
 q^2=\frac{M^2}{8\beta},\qquad\Lambda=-\frac{1}{16\beta},\qquad
 m^2=\omega^2+\frac{1}{8\beta},\qquad \omega^2>0.
 \label{eq:exceptional}
 \end{equation}
\end{enumerate}

Conversely, the conditions in either case are sufficient: together with~\eqref{eq:linearphi},~\eqref{eq:quadratic}, and metric functions satisfying~\eqref{eq:homogeneous}, they solve every field equation on the interval under consideration.
\end{theorem}
\begin{proof}
\textls[-20]{Theorem~\ref{thm:alignment} and the scalar equation establish~\eqref{eq:linearphi}, and the constant-scalar argument gives $q\ne0$. Differentiating~\eqref{eq:11} in $z$ yields}
\begin{equation}
 -8\omega^2F_{,zzz}=0.
\end{equation}

Since $\omega\ne0$, $F_{,zzz}=0$. By~\eqref{eq:linearphi}, this is $q^3F_{,\phi\phi\phi}=0$, proving~\eqref{eq:quadratic}. Thus $B=\beta q^2$ is constant.

If $A\ne0$,~\eqref{eq:case} fixes $m^2=4\omega^2$. Solving~\eqref{eq:11} and~\eqref{eq:zz} gives
\begin{equation}
 q^2=2(M^2+4B)\omega^2,\qquad
 \Lambda=\left(-2+\frac{4B}{M^2}\right)\omega^2.
\end{equation}

Substituting $B=\beta q^2$ gives~\eqref{eq:ordinary}. Since $q^2>0$, its denominator must be positive. Furthermore,
\begin{equation}
 A=M^2\frac{1-24\beta\omega^2}{1-8\beta\omega^2}
 \label{eq:Aordinary}
\end{equation}
shows why $1-24\beta\omega^2=0$ must be excluded from Case I.

If $A=0$, then $B=M^2/8$ and~\eqref{eq:11} requires $C=0$. These give $\beta q^2=M^2/8$ and $\Lambda=-q^2/(2M^2)$, so $\beta>0$. Equation~\eqref{eq:zz} now gives~\eqref{eq:exceptional}. Direct substitution verifies the three metric equations in each case. The scalar and mixed equations are already satisfied, so no further conditions are needed.
\end{proof}

The coupling condition applies to the scalar values the solution attains. A smooth function that is quadratic only on this interval is enough for a local solution. If $z$ covers the whole real line and $q\ne0$, then $\phi$ also covers the whole real line, so $F$ must be quadratic everywhere. Neither $c_0$ nor $c_1$ affects the solution parameters. The constant term has no local field equation, and the linear term has zero Hessian for~\eqref{eq:linearphi}. The linear coupling can still affect other geometries and their perturbations.

Both cases give $m^2>0$. The metric classes with $m^2\le0$ are therefore excluded by the equations, although we allowed them initially.

We also checked the equations directly in coordinates, using exact rational arithmetic. These calculations verified the Einstein tensor, $\GB=0$, and all the identities~\eqref{eq:productP}. We checked the contraction with a general symmetric Hessian component by component. Substitution of both sets of solution parameters, including the original-G\"odel example below, gave zero in every reduced field equation. These checks support the analytical proofs; the proofs themselves do not assume $m^2>0$.

\section{Exponential Dilatonic Coupling}\label{sec:exp}
Let $\alpha$ be the coupling amplitude and let $\gamma$ set its dependence on the scalar. Both parameters are real. The exponential coupling is
\begin{equation}
 F(\phi)=\alpha e^{\gamma\phi},\qquad\alpha\gamma\ne0,
 \label{eq:exponential}
\end{equation}

We require both parameters to be nonzero and take finite real scalar values.
\begin{corollary}[Exponential-coupling no-go theorem]\label{cor:exp}
The field equations of~\eqref{eq:action} with the exponential coupling~\eqref{eq:exponential} admit no rotating homogeneous G\"odel-type solution of the form~\eqref{eq:godel}. This holds for every smooth real scalar field, without assuming any symmetry for the scalar.
\end{corollary}
\begin{proof}
For a rotating solution Theorem~\ref{thm:alignment} enforces~\eqref{eq:linearphi} with $q\ne0$. But
\begin{equation}
 F_{,zzz}=\alpha\gamma^3q^3e^{\gamma(qz+\phi_0)}\ne0,
\end{equation}
contradicting the necessary coupling condition in Theorem~\ref{thm:classification}.
\end{proof}

This exclusion holds for either sign of $\alpha$, no matter how small its nonzero magnitude. It applies to the exact homogeneous metric~\eqref{eq:godel}. It does not rule out a nearby solution whose metric has a different coordinate dependence or a different product structure.

When $\alpha=0$ or $\gamma=0$, the coupling is constant. Case I then gives
\begin{equation}
 m^2=4\omega^2,\qquad\Lambda=-2\omega^2,\qquad q^2=2M^2\omega^2.
 \label{eq:GRbranch}
\end{equation}

The same solution is allowed for a linear $F$. It is the known causal Einstein--scalar geometry. Recovering it provides a simple check of the general result.

A second check is obtained by substituting~\eqref{eq:GRbranch} into the nonzero exponential theory. Defining
$E_{\mu\nu}=M^2(G_{\mu\nu}+\Lambda g_{\mu\nu})-T^\phi_{\mu\nu}-T^{\GB}_{\mu\nu}$, one finds
\begin{equation}
 E_{ab}=-8F_{,zz}\omega^2h_{ab},\qquad E_{zz}=E_{az}=0,
 \label{eq:residual}
\end{equation}
with $F_{,zz}=\alpha\gamma^2q^2e^{\gamma(qz+\phi_0)}$. This nonzero residual identifies the term that prevents the minimally coupled solution from solving the exponential theory unchanged.

For completeness, suppose that $\phi=\phi(z)$ is imposed, but rotation is not required. The same equations show that the exponential theory then allows only a constant scalar, $\Lambda=0$, and a locally Minkowski metric. This statement concerns that restricted scalar dependence. Our theorem derives $\phi=\phi(z)$ only when $\omega\ne0$; it does not classify arbitrary scalar fields on nonrotating metrics.

\section{Causality of the Solutions}\label{sec:causality}
\subsection{Regular-Axis Representatives}
For every classified rotating solution $m^2>0$. Write $m=\sqrt{m^2}>0$ and choose
\begin{equation}
 D(r)=\frac{\sinh(mr)}m,\qquad
 H(r)=\frac{2\omega}{m^2}[\cosh(mr)-1].
 \label{eq:HD}
\end{equation}

These functions have a regular axis with $D(0)=H(0)=0$ and $D'(0)=1$. For periodic $\varphi$,
\begin{align}
 D^2-H^2={}&\frac{4}{m^2}\sinh^2\!\left(\frac{mr}{2}\right)\nonumber\\
 &\times\left[1+\left(1-\frac{4\omega^2}{m^2}\right)
 \sinh^2\!\left(\frac{mr}{2}\right)\right].
 \label{eq:causaltest}
\end{align}

If $m^2<4\omega^2$, a critical radius $r_c$ exists beyond which the azimuthal circles are closed timelike curves. It is given by
\begin{equation}
 r_c=\frac2m\operatorname{arsinh}\left[
 \left(\frac{4\omega^2}{m^2}-1\right)^{-1/2}\right].
\end{equation}

If $m^2\ge4\omega^2$, then $D^2-H^2>0$ for $r>0$ and
$g^{tt}=-(D^2-H^2)/D^2<0$. For the standard regular-axis geometry with nonperiodic $t$ and no additional quotient identifications, $t$ is a global time function. This establishes stable causality on that spacetime. Different global identifications require a separate analysis.

\subsection{Case I: The Causal Solution}
For $A\ne0$, the equations require $m^2=4\omega^2$. In~\eqref{eq:HD},
\begin{equation}
 D^2-H^2=\frac{\sinh^2(|\omega|r)}{\omega^2}>0\qquad(r>0).
\end{equation}

The three-dimensional Ricci tensor, denoted by $R^{(3)}_{ab}$, is $R^{(3)}_{ab}=-2\omega^2h_{ab}$. This factor is therefore three-dimensional anti-de Sitter spacetime, denoted by $\AdS_3$. The full metric is locally $\AdS_3\times\mathbb R$, where $\mathbb R$ denotes the flat real line. The interpretation of G\"odel-type metrics in terms of three-dimensional anti-de Sitter geometries has also been developed in earlier work~\cite{Rooman,Li}.

The observers with four-velocity $e_0$ rotate. However, the scalar stress in the three-dimensional part of the metric is proportional to $h_{ab}$, and the coupling contribution has the same form. These tensors do not select a unique timelike rest frame. The geometry therefore admits rotating observers, but this alone does not establish that the matter defines a rotating universe.

\subsection{Case II: Causal and Acausal Solutions}
For $A=0$, the relation between the metric parameters is
\begin{equation}
 m^2-4\omega^2=\frac{1}{8\beta}-3\omega^2.
\end{equation}

For $\beta>0$, introduce the dimensionless parameter $y=24\beta\omega^2>0$. Then
\begin{equation}
 \frac{m^2}{4\omega^2}=\frac{y+3}{4y}.
\end{equation}

Table~\ref{tab:cases} gives the causal properties of the two cases. At $y=1$, the parameters in Case I approach those in Case~II, with $A=0$ and $m^2=4\omega^2$. This point is included in Case II, so the two cases do not overlap.

\begin{table}[H]
\centering
\small

\newdimen\tablewidth
\tablewidth=\textwidth
\advance\tablewidth by -48pt

\vspace{-8pt}

\caption{Background geometry and causality for the classified rotating solutions. Causality refers to the standard regular-axis spacetime~\eqref{eq:HD} without additional identifications. The dimensionless parameter $y=24\beta\omega^2$ is used when $\beta>0$.}\label{tab:cases}
\begin{tabular}{m{0.1\tablewidth}<{\centering}m{0.4\tablewidth}<{\centering}m{0.1\tablewidth}<{\centering}m{0.4\tablewidth}<{\centering}}
\toprule
\textbf{Case} & \textbf{Parameter Condition} & $\boldsymbol{m^\textbf{2}/(\textbf{4}\omega^\textbf{2})}$ & \textbf{Causal Property}\\
\midrule
I: $A\ne0$ & Equation~\eqref{eq:ordinary} & $1$ & Global time function\\
II: $A=0$ & $0<y<1$ & $>$1 & Global time function\\
II: $A=0$ & $y=1$ & $1$ & Global time function\\
II: $A=0$ & $y>1$ & $<$1 & Timelike circles for $r>r_c$\\
\bottomrule
\end{tabular}
\end{table}

In particular, choose
\begin{align}
 \omega^2&=\frac{1}{8\beta},\qquad
 m^2=\frac{1}{4\beta}=2\omega^2,\nonumber\\
 q^2&=\frac{M^2}{8\beta},\qquad
 \Lambda=-\frac{1}{16\beta}.
 \label{eq:godelexample}
\end{align}

This has the original G\"odel metric parameter ratio, supported here by the canonical scalar and its quadratic Gauss--Bonnet coupling, with no separately prescribed fluid. Substitution gives $F_{,zz}=\beta q^2=M^2/8$ and $C=0$, so the three-dimensional equations cancel identically and~\eqref{eq:zz} is satisfied. Equation~\eqref{eq:godelexample} is a formal exact background in the specified theory; it does not establish a viable cosmology.

The solutions with $A=0$ need a separate stability analysis. The coefficient cancels in the reduced equations, but this does not determine the kinetic coefficients of all four-dimensional perturbations. Those must be calculated from the full field equations. We have not established stability or a well-posed initial-value problem for either case.

\section{Relation to Previous Constructions and Scope}\label{sec:discussion}
The scalar-supported solution~\eqref{eq:GRbranch} is already known. Rebou\c{c}as and Tiomno studied the homogeneous metrics and their scalar sources~\cite{RT}. Kanti and Vayonakis obtained linear scalar profiles and the causal relation $m^2=4\omega^2=-2\Lambda$, written here in our notation, in their neutral analysis~\cite{KV}. Their Equation~(3.19) gives an Einstein--scalar action without a Gauss--Bonnet term. We recover this solution when $F_{,zz}=0$, and determine how the parameters change when a quadratic coupling contributes to the metric equation.

A vanishing invariant does not necessarily have a vanishing metric variation. The general action in Ref.~\cite{KV}, Equation~(2.1), contains a scalar-dependent Gauss--Bonnet coefficient, whereas its displayed metric Equation~(2.11) contains no derivatives of that coefficient. Our Equation~\eqref{eq:productP} and \eqref{eq:generalblockstress} exhibit the term that survives in the present theory. This does not invalidate solutions of the explicitly minimally coupled action. The action written in their Section~6 also omits the Gauss--Bonnet term and is treated to first order in the string parameter. Our residual~\eqref{eq:residual} tests the specified action~\eqref{eq:action}, not every model considered in that reference.

Barrow and D\k{a}browski~\cite{BD} use a string-frame action with a dilaton prefactor, additional curvature terms, and axion interactions. A change of frame also transforms the derivative couplings, so their solutions are not automatically solutions of~\eqref{eq:action}. The Horndeski models of Ref.~\cite{Geng} and the string embeddings of Ref.~\cite{Li} likewise contain different interactions or additional fields. The higher-curvature theory studied in Ref.~\cite{Nascimento} also differs from a canonical scalar with the coupling $F(\phi)\GB$.

G\"urses~\cite{Gurses} keeps the derivatives of the coupling and obtains solutions subject to additional conditions on the scalar Hessian and the metric. In our quadratic solutions, the Hessian has only one nonzero component, $F_{,zz}$; this falls outside the case solved there. Ref.~\cite {Barjasic} also discusses the difficulty of applying more general symmetry-inheritance arguments to scalar--Gauss--Bonnet interactions. For the metric considered here, the product-curvature identities and the rotating frame give a direct proof.

Our result applies to one canonical real scalar. With several fields, the transverse equations contain sums of gradient products, and the argument forcing each derivative to vanish need not work. Complex scalars, other kinetic terms, additional matter, scalar potentials, and more general rotating metrics require separate calculations. The present result classifies the exact solutions of~\eqref{eq:action} within~\eqref{eq:godel} and \eqref{eq:homogeneous}; it does not exclude rotating solutions elsewhere in scalar--Gauss--Bonnet gravity.

\section{Conclusions}
The full scalar--Gauss--Bonnet equations determine both the allowed couplings and the corresponding homogeneous G\"odel-type solutions. Starting with an arbitrary real field $\phi(t,r,\varphi,z)$, we find that rotation forces $\phi=qz+\phi_0$. The scalar dependence is therefore derived, rather than assumed.

The Gauss--Bonnet invariant is zero on these metrics, but the coupling still contributes $T^{\GB}_{ab}=8F_{,zz}G^{(3)}_{ab}$ to the metric equations. Those equations require $F_{,zz}$ to be constant. Since $q\ne0$, the coupling must be at most quadratic over the scalar values the solution reaches. A nonconstant exponential coupling cannot satisfy this condition. Hence the theory with an exponential scalar--Gauss--Bonnet coupling has no rotating homogeneous G\"odel-type solution, even when no symmetry is imposed on the scalar.

For a quadratic coupling, there are two possibilities. Case I, $M^2-8F_{,zz}\ne0$, gives the causal relation $m^2=4\omega^2$ and includes the known Einstein--scalar solution. Case II, $M^2-8F_{,zz}=0$, allows both causal and acausal metrics. It also includes the original G\"odel relation $m^2=2\omega^2$, now supported by the scalar and its curvature coupling without a separate fluid.

Table~\ref{tab:contributions} summarizes what the present analysis adds to the cited results for minimally coupled scalars and string-inspired models.

\begin{table}[H]
\centering
\footnotesize

\newdimen\tablewidth
\tablewidth=\textwidth
\advance\tablewidth by -36pt

\vspace{-8pt}

\caption{What is known from earlier work, and what the present calculation adds. All results in the last column concern the action~\eqref{eq:action} and the homogeneous metric~\eqref{eq:godel}.}\label{tab:contributions}

\begin{tabular}{m{0.16\tablewidth}<{\raggedright}m{0.42\tablewidth}<{\raggedright}m{0.42\tablewidth}<{\raggedright}}
\toprule
\textbf{Question} & \textbf{Earlier Results} & \textbf{Result Obtained Here}\\
\midrule
Causal geometry & The minimally coupled solution with $m^2=4\omega^2$ is known~\cite{RT,KV}. & Recovered for $F_{,zz}=0$; its parameters are also determined when a quadratic coupling contributes.\\\midrule
Scalar dependence & Ref.~\cite{KV} considers stationary, axisymmetric scalars and derives linear dependence on $z$. & Even an arbitrary $\phi(t,r,\varphi,z)$ is forced to be $qz+\phi_0$ when $\omega\ne0$.\\\midrule
Gauss--Bonnet term & The identity $\GB=0$ on these geometries was already recognized~\cite{BD,KV}. & Its surviving metric contribution is retained explicitly: $T^{\GB}_{ab}=8F_{,zz}G^{(3)}_{ab}$.\\\midrule
Allowed couplings & The minimally coupled analyses do not classify variable scalar--Gauss--Bonnet couplings. & The coupling must be at most quadratic. A nonconstant exponential coupling is excluded.\\\midrule
Original G\"odel metric & Gödel’s original solution satisfies Einstein’s equations with pressureless matter (dust) and a negative cosmological constant ~\cite{Godel}. & A quadratic coupling supports the same metric parameter ratio without an additional fluid, when $M^2-8F_{,zz}=0$.\\
\bottomrule
\end{tabular}
\end{table}

These are statements about exact solutions, not their stability. In particular, the cancellation in Case II must be examined using the full perturbation equations before its physical significance can be assessed. The next questions are the stability of the quadratic solutions and the effect of allowing a more general rotating metric or additional dynamical fields.

		\section*{Author Contributions}
A.S.: Conceptualization, methodology, formal analysis, writing---original draft preparation; M.A.: Software, investigation, validation, visualization;
D.B.: Formal analysis, validation, writing---reviewing and editing. All authors have read and agreed to the published version of the manuscript.

		\section*{Funding}
This research received no external funding.

		\section*{Data Availability Statement}
Not applicable.

		\section*{Conflicts of Interest}
The authors declare no conflict of interest.

\section*{Use of AI and AI-Assisted Technologies}

During the preparation of this work, the authors used ChatGPT to assist in preparing the LaTeX manuscript and
verifying the results. After using this service, the author reviewed and edited the content as needed and takes full
responsibility for the content of the published article.

\end{document}